# Layer-Selective Correlations and Bilayer-Dominated $s_{\pm}$ Pairing in a Hybrid-Stacked $La_7Ni_5O_{17}$ Film

Guanlin Li[1], Haoliang Shi[1], Guiyan Dong[1], Chengda Li[1], Fengshuo Liu[1], Fubo Tian[1,*], Dao-Xin Yao[2,*], Defang Duan[1,*]

[1]*Key Laboratory of Material Simulation Methods & Software of Ministry of Education, State Key Laboratory of High Pressure and Superhard Materials, College of Physics, Jilin University, Changchun 130012, China*

[2]*Institute of Neutron Science and Technology, Guangdong Provincial Key Laboratory of Magnetoelectric Physics and Devices, State Key Laboratory of Optoelectronic Materials and Technologies, School of Physics, Sun Yat-sen University, Guangzhou 510275, China*

*Corresponding authors: tianfb@jlu.edu.cn (F.T.), yaodaox@mail.sysu.edu.cn (D.-X.Y.), duandf@jlu.edu.cn (D.D.)

## Abstract

Hybrid stacking provides a route to redistribute the low-energy electronic degrees of freedom in layered nickelates, but its consequences for electronic correlations and superconducting pairing remain incompletely understood. Here we develop a layer-resolved description of stoichiometric $La_7Ni_5O_{17}$ in the relaxed, epitaxially strained 2323 film. Density functional theory (DFT) and Wannier downfolding yield a ten-orbital Ni-$e_g$ Hamiltonian with seven bands crossing the Fermi level (EF), where weak direct bilayer-trilayer hopping keeps the $d_{z^2}$ manifolds largely block-separated while selectively hybridizing nearly degenerate $d_{x^2-y^2}$ sheets. Screened interactions from the constrained random-phase approximation (cRPA) are used in charge-self-consistent dynamical mean-field theory (DMFT), while self-consistent ten-orbital fluctuation-exchange (FLEX) calculations and linearized Eliashberg equations probe dynamical spin fluctuations and superconducting pairing. Both many-body approaches establish a consistent coherence hierarchy, with the bilayer more strongly renormalized than the outer and inner trilayer planes. Near M, a shallow bilayer-derived $d_{z^2}$ band crosses $E_F$ while a flatter trilayer-derived $d_{z^2}$ branch remains below $E_F$, and correlations compress their splitting into a near-$E_F$ ridge and a prominent occupied peak near $-52$ meV, offering a natural microscopic assignment consistent with the $\gamma^{II}$ and $\gamma^{III}$ features observed by photoemission. Within dynamical FLEX, strong antiferromagnetic interlayer $d_{z^2}$ spin fluctuations stabilize a robust, block-selective, bilayer-dominated $A_1$ ($s_{\pm}$) spin-singlet pairing instability whose Eliashberg eigenvalue exceeds unity at low temperature, decisively leading a subordinate trilayer-dominated $A_1$ ($s_{\pm}$) mode and a competing $B_1$ singlet channel.

## 1 Introduction

The discovery of superconductivity in pressurized bilayer $La_3Ni_2O_{7-\delta}$ established layered Ruddlesden-Popper nickelates as a setting for unconventional superconductivity [1,2]. Superconductivity has since been reported in pressurized trilayer $La_4Ni_3O_{10-\delta}$ and in coherently strained bilayer films at ambient pressure [3–5]. Hybrid stacking extends this landscape further: pressure induces superconductivity in alternating single-layer-bilayer $La_5Ni_3O_{11}$, while atomically assembled thin-film superstructures provide direct control over the sequence of nickelate blocks [6,7]. These developments shift attention from individual Ruddlesden-Popper members to how the stacking sequence redistributes the low-energy electronic degrees of freedom. Both Ni $d_{x^2-y^2}$ and $d_{z^2}$ states contribute near the Fermi level, and their relative energies and interlayer hybridization respond to pressure, epitaxial strain, carrier filling, and film thickness [6–22]. These control parameters jointly modify the bandwidths, apical Ni-O distances, and crystal-field position of the $d_{z^2}$ manifold, linking structural tuning to low-energy electronic reconstruction.

These materials are intrinsically multiorbital, yet existing calculations have not converged on a common microscopic picture. Large interlayer hopping in the $d_{z^2}$ channel produces bonding and antibonding combinations whose proximity to the Fermi level can alter both the Fermi surface and the magnetic response [10–12,23]. Dynamical mean-field theory (DMFT) and related correlated-electron calculations further reveal pronounced orbital selectivity and sensitivity to Hund coupling and nonlocal interlayer correlations in bilayer and trilayer nickelates [24–31]. Complementary theoretical studies identify sign-changing s- and d-wave pairing channels, with their relative stability depending on orbital content, interlayer coupling, and interaction parameters [11,12,27,32–41]. These results assign different roles to the $d_{x^2-y^2}$ sheets, $d_{z^2}$ molecular states, and interorbital scattering, so Fermi-surface topology alone cannot settle the alternatives. The question becomes sharper in the 2323 architecture, where bilayer and trilayer blocks share one periodic structure. The bilayer planes, outer trilayer planes, and inner trilayer plane form three inequivalent Ni environments with a common chemical potential. It is therefore necessary to determine whether interblock hybridization homogenizes their electronic response or preserves distinct layer-resolved correlations and magnetic fluctuations.

Recent thin-film experiments directly constrain this problem. Under nominally identical compressive epitaxial strain, the 1212, 2222, and 2323 films are superconducting, whereas the 1313 film remains nonsuperconducting [7]. This contrast indicates that strain alone does not determine the electronic outcome and identifies the stacking sequence as an independent control parameter. In 2323, angle-resolved photoemission spectroscopy (ARPES) resolves a dispersive $\gamma^{II}$ branch associated with a hole pocket and a flatter $\gamma^{III}$ branch below the Fermi level. Polarization dependence assigns both branches predominantly to Ni $d_{z^2}$ states [7], extending the orbital selectivity observed in superconducting bilayer films [42]. Interpreting these features requires care because ARPES measures an occupied, matrix-element-weighted spectral intensity with finite energy and momentum resolution [43]. A shallow and broadened state below the Fermi level can thus retain appreciable near-Fermi-level intensity without defining a strict zero-energy Fermi-surface sheet. Photon energy and polarization matrix elements can additionally redistribute intensity among orbitals, so matching relative brightness is not equivalent to matching a dispersion. These effects are especially consequential when the energy of a shallow band is comparable to the experimental resolution. A meaningful theory-experiment comparison must consequently distinguish quasiparticle topology from the visibility of occupied spectral weight.

Calculations of the 2323 compound have so far provided complementary but separate views of this problem. For the high-symmetry structure under pressure, a multiorbital random-phase approximation (RPA) study found a trilayer $d_{z^2}$ hole pocket, antiferromagnetic fluctuations, and a leading $s_{\pm}$ pairing tendency [13]. A broader study combining density functional theory (DFT) with DMFT identified quasiparticle coherence and local spin fluctuations as useful organizing quantities across Ruddlesden-Popper nickelates, and proposed the bilayer-trilayer sequence as a favorable candidate [14,15]. Strain-engineering studies on bilayer $La_3Ni_2O_7$ further show that biaxial strain tunes octahedral distortions, low-energy $d_{z^2}$ band positions, and pairing tendencies, while cautioning that epitaxial compression need not reproduce every pressure-driven electronic reconstruction [16–18]. A recent study focused on $La_7Ni_5O_{17}$ reports that pressure and biaxial strain both suppress octahedral tilts, while modifying the trilayer $d_{z^2}$ bonding band in different ways [19]. Together, these studies establish the structural sensitivity of the low-energy bands but leave unresolved how layer-resolved correlations, occupied spectral intensity, and pairing are connected in the strained 2323 structure.

Here we develop a layer-resolved description of stoichiometric $La_7Ni_5O_{17}$ in the 2323 stacking, using the in-plane lattice constant of the superconducting thin-film superstructure. DFT combined with Wannier downfolding yields a ten-orbital Ni-$e_g$ low-energy Hamiltonian with seven bands crossing the Fermi energy ($E_F$). The constrained random-phase approximation (cRPA) determines the screened local interaction scale used in charge-self-consistent DMFT, which resolves the layer- and orbital-dependent correlations and occupied photoemission spectra of the normal state. To capture nonlocal spin fluctuations and retarded finite-frequency pairing across all ten bands, we perform self-consistent multiorbital fluctuation-exchange (FLEX) calculations coupled to the linearized Eliashberg equation directly on the validated ten-orbital Wannier model. Both DMFT and FLEX reveal a consistent layer- and orbital-resolved coherence hierarchy with comparable renormalization scales, with the strongest correlations residing in the bilayer and the weakest in the inner trilayer plane, consistent with the weak direct bilayer-trilayer hopping that preserves block-distinct $d_{z^2}$ manifolds even where nearly degenerate $d_{x^2-y^2}$ sheets hybridize. Near M, the shallow bilayer-derived $d_{z^2}$ band crosses $E_F$ while the flatter trilayer-derived $d_{z^2}$ branch stays occupied, and correlations compress their splitting into a near-$E_F$ ridge and an occupied peak near $-52$ meV, offering a natural microscopic assignment consistent with the $\gamma^{\mathrm{II}}$ and $\gamma^{\mathrm{III}}$ features observed by ARPES. In the FLEX pairing analysis, antiferromagnetic interlayer $d_{z^2}$ spin fluctuations drive a robust, strongly block-selective, bilayer-dominated $A_1$ ($s_\pm$) spin-singlet instability that decisively outcompetes a subleading trilayer-dominated $s_\pm$ mode and a competing $B_1$ singlet channel across interaction, Hund-coupling, double-counting, and crystal-field variations. These findings establish layer-selective correlations and bilayer-dominated interlayer $s_\pm$ pairing as defining characteristics of the strained 2323 nickelate film.

# 2 Methods

## 2.1 Structural model and density-functional calculations

We model the epitaxially strained 2323 film using a thin-film unit cell containing one bilayer (BL) and one trilayer (TL) $NiO_2$ block with stoichiometric composition $La_7Ni_5O_{17}$, isolated along the out-of-plane $c$ axis by an approximately 20 Å vacuum layer. The in-plane lattice parameters are fixed to the experimental epitaxial film value, $a = b = 3.754$ Å [7], and the unit-cell dimensions are held fixed while all internal atomic coordinates are relaxed, with an electrostatic dipole correction applied along $z$ for the asymmetric film, until the maximum residual force falls below 0.002 eV/Å, preserving tetragonal $P4mm$ symmetry.

The DFT electronic structure is calculated with the Vienna *Ab initio* Simulation Package (VASP) using the Perdew-Burke-Ernzerhof generalized-gradient approximation and projector augmented-wave potentials [44–46]. The plane-wave cutoff is 600 eV, with Gaussian smearing of 0.05 eV and an electronic energy convergence threshold of $10^{-8}$ eV, retaining the out-of-plane dipole correction throughout. Structural relaxations, self-consistent field calculations, and density-of-states evaluations use a $\Gamma$-centered $17 \times 17 \times 1$ **k**-point mesh. The dense Fermi surface is sampled on a $53 \times 53 \times 1$ mesh, and the ten-orbital Ni-$e_g$ Wannier Hamiltonian is constructed on a $13 \times 13 \times 1$ mesh.

## 2.2 Wannier Hamiltonian and constrained interactions

We construct a low-energy Hamiltonian with Wannier90 from the same DFT electronic structure [47]. Two Ni-$e_g$ orbitals are retained on each of the five Ni sites, giving ten Wannier functions in total. The Wannier interpolation reproduces the low-energy DFT dispersions and Fermi-surface topology.

Screened local Coulomb interactions are obtained within cRPA by excluding polarization processes internal to the retained Ni-$e_g$ subspace [48]. Averaging the onsite matrix elements over the five Ni sites yields 4.783 eV for the intraorbital repulsion, 3.571 eV for the interorbital direct repulsion, and 0.549 eV for the Hund exchange, as listed in Table S1. Within the spherical density-density Slater scheme, we adopt $F^4/F^2 = 0.625$ with $J = (F^2 + F^4)/14$ and average intraorbital repulsion $F^0 + (8/7)J$. These relations set the effective parameters $U = F^0 = 4.00$ eV and $J = 0.684$ eV employed in the EDMFTF impurity calculations.

## 2.3 Charge-self-consistent DMFT

The charge-self-consistent DFT+DMFT calculations are carried out at 100 K within the WIEN2k full-potential framework and the EDMFTF implementation [49–51]. The five crystallographically inequivalent Ni sites are treated as separate two-orbital correlated $e_g$ impurities. We use a density-density Hubbard-Kanamori interaction in the Ising form with the effective Slater parameters given above, nominal double counting, and a hybridization-expansion continuous-time quantum Monte Carlo impurity solver [52,53]. The nominal double-counting potential $V_{\mathrm{DC}} = U(n_d^0 - 1/2) - (J/2)(n_d^0 - 1)$ uses formal $e_g$ occupancies $n_d^0 = 1.50$ for BL and 1.33 for each TL environment. Each impurity problem is sampled with $10^7$ Monte Carlo measurements after a $10^5$-step warmup and retains 400 Matsubara frequencies. The charge-self-consistency loop is iterated for up to 30 cycles, with up to 100 underlying DFT iterations per cycle, and the charge and energy loops are converged to $10^{-5}$ e per unit cell and $10^{-5}$ Ry, respectively.

## 2.4 Real-frequency spectra and occupied intensity

Real-frequency spectra are obtained by analytically continuing the Matsubara self-energy with the maximum-entropy (MaxEnt) method [54] and evaluating the lattice Green function in the correlated subspace,

$$G(k,\omega)=[(\omega+\mu+i\eta)I-H_0(k)-\Sigma_{corr}(\omega)]^{-1}.$$

The spectral function is defined as $A(k,\omega)=-\mathrm{ImTr}G(k,\omega)/\pi$, evaluated with broadening $\eta = 0.025$ eV and the double-counting-subtracted real-frequency self-energy $\Sigma_{\mathrm{corr}}(\omega) = \Sigma(\omega) - V_{\mathrm{DC}}$.

For comparison with occupied ARPES, we use the matrix-element-independent approximation $I_{occ}(k,\omega) \propto f(\omega,T)A(k,\omega)$, followed by convolution with a Gaussian energy-response function. This procedure is standard in comparisons between many-body spectral functions and ARPES data [43,55–60]. Explicit photon-dependent dipole matrix elements and additional momentum resolution are not included.

## 2.5 Multiorbital fluctuation-exchange (FLEX) and Eliashberg equations

To evaluate dynamical nonlocal spin fluctuations and superconducting pairing across all ten Ni-$e_g$ bands, we perform self-consistent two-dimensional multiorbital FLEX calculations [12,61–67] directly on the time-reversal- and $D_4$-symmetrized ten-orbital Wannier Hamiltonian $H_0(\mathbf{k})$ of Table 1 at formal stoichiometric filling $n = 7.0$ electrons per five-Ni unit cell. Applying FLEX to the bare ten-band model avoids double-counting local DMFT spin fluctuations while retaining full momentum- and frequency-dependent self-energy feedback $\Sigma(\mathbf{k}, i\omega_n)$. Moderate effective interactions below the local cRPA scale are adopted so that the perturbative spin susceptibility remains controlled near magnetic criticality. On each Ni site, local two-orbital Hubbard-Kanamori interactions are parameterized in spin-rotationally invariant form with intraorbital repulsion $U$, Hund exchange $J = J'$, and interorbital repulsion $U' = U - 2J$, spanning $U$ = 1.0–3.0 eV, $J/U$ = 0.15 and 0.25, and $T$ = 29–116 K. In the self-consistent loop, the dressed Green function $G(\mathbf{k}, i\omega_n) = [(i\omega_n + \mu)I - H_0(\mathbf{k}) - \Sigma(\mathbf{k}, i\omega_n)]^{-1}$ determines the irreducible particle-hole bubble $\chi_0(\mathbf{q}, i\nu_m)$, the spin and charge susceptibilities $\chi_s = (I - \chi_0 U_s)^{-1}\chi_0$ and $\chi_c = (I + \chi_0 U_c)^{-1}\chi_0$, and the dynamical FLEX self-energy $\Sigma(\mathbf{k}, i\omega_n)$, with $\mu$ updated at every step to enforce $n = 7.0$. Imaginary-time and Matsubara convolutions use the intermediate-representation sparse-sampling (FLEX+IR) framework implemented via the sparse-ir library [63,65–67] with Pulay mixing. Following standard nickelate FLEX practice [12,62,64], our baseline subtracts the Hermitian static self-energy estimate $\Sigma_{\mathrm{stat}}(\mathbf{k}) = [\Sigma(\mathbf{k}, i\omega_0) + \Sigma^\dagger(\mathbf{k}, i\omega_0)]/2$ at the lowest Matsubara frequency to avoid double-counting DFT band shifts while retaining full dynamical renormalization, whereas local-only static subtraction and raw Hartree-Fock FLEX are evaluated as robustness checks. Four-point linear-fit quasiparticle weights $Z_4$ are extracted identically to DMFT, as in Table 3.

Superconducting instabilities are obtained from the linearized Eliashberg equation in the spin-singlet and spin-triplet sectors, $\lambda\Delta(\mathbf{k}, i\omega_n) = -(T/N_k)\Sigma_{\mathrm{k}',\mathrm{n}'} V^{\mathrm{s/t}}(\mathbf{k} - \mathbf{k}', i\omega_n - i\omega_{n'})[G(\mathbf{k}', i\omega_{n'})\Delta(\mathbf{k}', i\omega_{n'})G^{\mathrm{T}}(-\mathbf{k}', -i\omega_{n'})]$, with canonical pairing kernels $V^{\mathrm{s}} = (U_s + U_c)/2 + (3/2)U_s\chi_s U_s - (1/2)U_c\chi_c U_c$ and $V^{\mathrm{t}} = -U_s - (1/2)U_s\chi_s U_s - (1/2)U_c\chi_c U_c$. Broad parameter sweeps employ 32 × 32 momentum meshes, benchmark analyses use 64 × 64 meshes, and 96 × 96 calculations confirm momentum-grid convergence. To probe incipient-$\gamma$ sensitivity, external downward onsite shifts $\Delta\varepsilon_{\mathrm{BL},z^2} = -0.10$ to $-0.35$ eV are additionally applied at fixed $n = 7.0$. Further implementation and convergence details are provided in the Supporting Information.

# 3 Results

## 3.1 Validated ten-orbital electronic structure

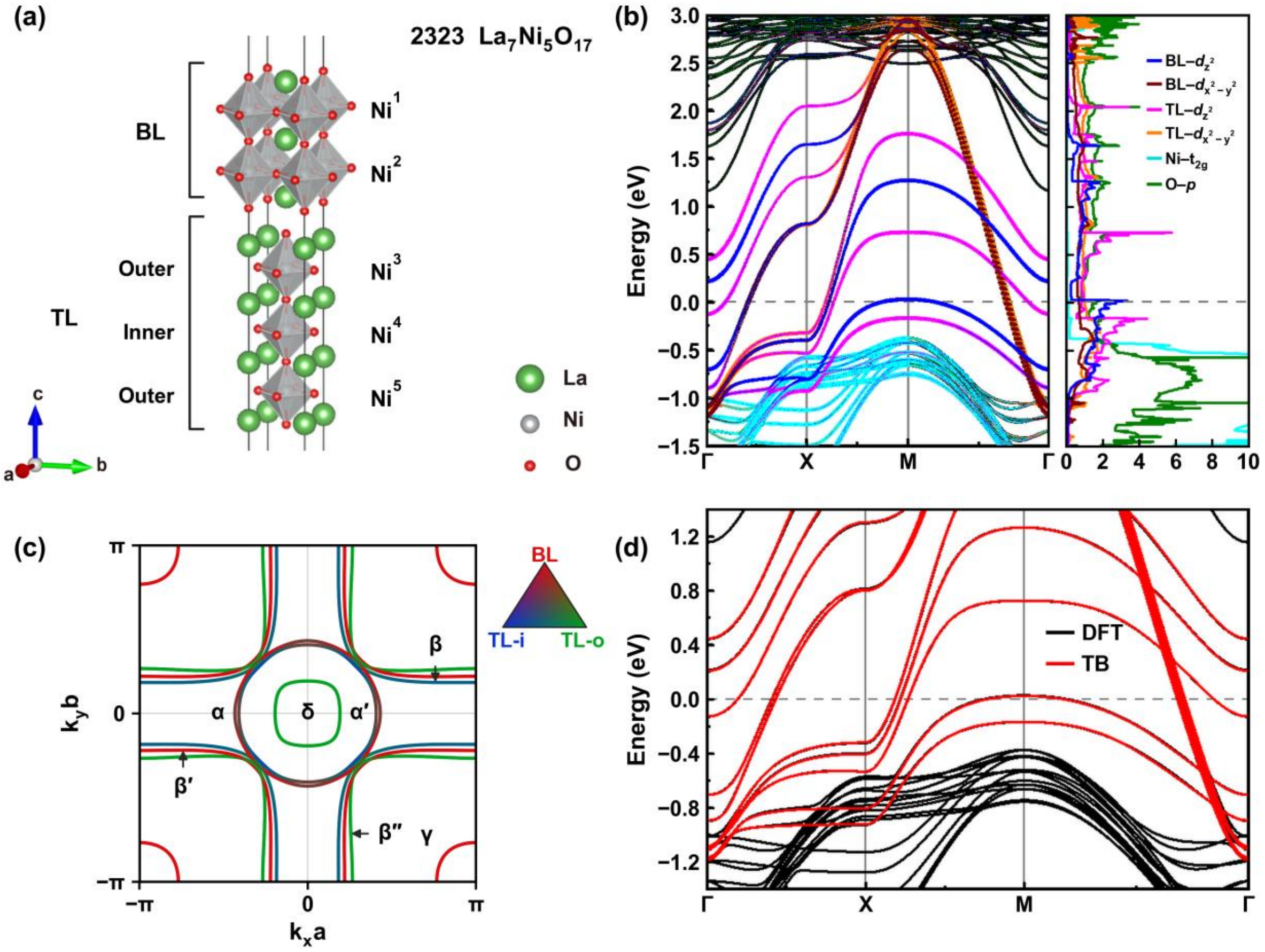

**Figure 1.** Low-energy electronic structure of the 2323 $La_7Ni_5O_{17}$ film. (a) Relaxed film slab containing a bilayer (BL) and a trilayer (TL). $Ni^1$ to $Ni^5$ are numbered in descending order of fractional $z$ along the slab. (b) DFT bands along Γ–X–M–Γ and projected density of states (DOS), resolved by layer and orbital. (c) Layer composition of the seven DFT Fermi contours at $k_z = 0$. The ternary color scale gives the relative BL, TL-inner, and TL-outer contributions to the projected Ni $e_g$ weight. (d) Comparison of the DFT and ten-orbital Wannier dispersions along Γ–X–M–Γ plotted relative to $E_F$.

Figure 1 summarizes the one-particle starting point for the many-body calculations. Figure 1(a) shows one bilayer (BL) and one trilayer (TL) block in the relaxed 2323 $La_7Ni_5O_{17}$ film. The two outer $NiO_2$ planes of the TL flank its inner plane. The five Ni sites in the film are crystallographically inequivalent. For comparison with the parent nickelates $La_3Ni_2O_7$ and $La_4Ni_3O_{10}$, we group the sites by their positions within the blocks into two BL sites, two TL outer sites, and one TL inner site. The in-plane lattice constants are fixed at $a = b = 3.754$ Å, consistent with the epitaxial constraint used for the experimental 2323 films [7]. The relaxed structure has an in-plane Ni-O distance of approximately 1.877 Å, and the apical Ni-O distances averaged within each group are 2.110, 2.077, and 2.006 Å for BL, TL outer, and TL inner, respectively.

The orbital-resolved DFT bands and density of states (DOS) in Fig. 1(b) show that the near-$E_F$ manifold is dominated by Ni-$e_g$ character, with both $d_{z^2}$ and $d_{x^2-y^2}$ contributing to the dispersive states, while the Ni-$t_{2g}$ and O-$2p$ states lie at lower energies and are integrated out of the low-energy model. The layer-resolved projections reveal pronounced differentiation between the BL and TL sectors. Within each block, vertical coupling between adjacent apical-oxygen-sharing $NiO_2$ planes splits the $d_{z^2}$ states into bonding and antibonding combinations in the BL and into bonding, nonbonding, and antibonding branches in the TL. As shown in Fig. S1, the TL-inner $d_{z^2}$ weight is shifted to higher energy relative to TL-outer, demonstrating that the inner and outer TL planes constitute inequivalent local environments already at the one-particle level. Such block-dependent molecular-orbital splitting and multiorbital Fermiology are shared across hybrid multilayer nickelates [13,20,21,68].

Figure 1(c) resolves the layer composition of the seven $k_z = 0$ Fermi-level contours, while Fig. S2 gives their complementary $d_{z^2}$ and $d_{x^2-y^2}$ orbital weights. Three electron-like contours surround $\Gamma$, comprising a small inner pocket $\delta$ and two larger, nearly concentric sheets $\alpha$ and $\alpha'$. Both $\alpha$ and $\alpha'$ are predominantly $d_{x^2-y^2}$-derived, with median $d_{x^2-y^2}$ weights of roughly 81–83%. Because the BL and TL $d_{x^2-y^2}$ dispersions approach near degeneracy around $\Gamma$, even the weak direct BL-TL hopping mixes these two sheets appreciably near their momentum-space crossings. Consequently, $\alpha$ carries a median BL share of about 72% together with 28% TL weight, whereas $\alpha'$ is predominantly TL-derived, with median contributions of roughly 43% from TL-inner, 36% from TL-outer, and 12% from the BL. By contrast, the three zone-boundary hole-like sheets $\beta$, $\beta'$, and $\beta''$ and the M-centered hole pocket $\gamma$ preserve distinct block character. Specifically, $\gamma$ is nearly pure BL (>99%), $\beta'$ is predominantly BL, $\beta$ draws mainly from the TL-inner and TL-outer planes, and both $\delta$ and $\beta''$ reside almost entirely on the TL-outer planes (~99%), with ~98% $d_{z^2}$ weight on $\delta$ versus ~54% $d_{z^2}$ and 46% $d_{x^2-y^2}$ on $\beta''$. Away from the near-degenerate $d_{x^2-y^2}$ crossings, the energy-separated $d_{z^2}$-rich manifolds therefore remain largely decoupled by block.

Figure 1(d) compares the first-principles DFT band structure with the ten-orbital Wannier interpolation. The interpolation accurately reproduces the low-energy DFT dispersions within a few meV near $E_F$ and preserves the ordering of the two $d_{z^2}$-dominated branches around $M$: the BL-derived band edge lies ~25 meV above $E_F$, whereas the flatter TL-derived $d_{z^2}$ branch remains ~0.17 eV below $E_F$. Consequently, only the BL-derived branch crosses $E_F$ to form the $\gamma^{\mathrm{II}}$ pocket without a $\gamma^{\mathrm{III}}$ crossing from the TL sector, consistent with ARPES observations on nickelate thin-film superstructures [7].

For a compact quantitative description, Table 1 lists selected matrix elements of the ten-orbital Wannier Hamiltonian, using $z \equiv d_{z^2}$ and $x \equiv d_{x^2-y^2}$ with diagonal onsite energies quoted relative to the Wannier Fermi level. The $d_{z^2}$ interplane hopping is −0.560 eV within the BL and −0.563 and −0.605 eV for the two adjacent outer-inner bonds within the TL. Their magnitudes exceed those of the corresponding in-plane $d_{z^2}$ hoppings. This is the tight-binding signature of the molecular-orbital splitting in the two blocks. By contrast, the in-plane $d_{x^2-y^2}$ hoppings are roughly −0.472 to −0.464 eV, and the nearest-neighbor interorbital amplitudes range from 0.215 to 0.240 eV. Thus, neither the interplane bonding nor the in-plane $e_g$ hybridization can be discarded in a minimal description. The nearest BL-TL $d_{z^2}$ hopping is only about −0.024 eV, more than an order of magnitude smaller than the intrablock values. The Hamiltonian therefore combines strong intrablock molecular-orbital coupling with substantial in-plane $e_g$ hybridization, while retaining distinct layer character across the weaker BL-TL interface.

**Table 1.** Selected onsite energies and hopping amplitudes of the ten-orbital Ni-$e_g$ Wannier Hamiltonian for the film. Here $z$ and $x$ denote $d_{z^2}$ and $d_{x^2-y^2}$, respectively. All entries are in eV. Onsite energies and in-plane hoppings are averaged within the BL ($Ni^1$ and $Ni^2$) and TL outer ($Ni^3$ and $Ni^5$) groups. The TL inner column gives the value for $Ni^4$. Site labels follow Fig. 1(a). Interplane hoppings are listed separately for each bond. These averages are for compact comparison only. The many-body calculations retain the separate Wannier parameters of all five inequivalent Ni sites.

| Parameter | BL | TL outer | TL inner |
| --- | --- | --- | --- |
| $\varepsilon_z - E_F$ | 0.311 | 0.371 | 0.554 |
| $\varepsilon_x - E_F$ | 0.816 | 0.842 | 0.924 |
| $\Delta_{eg} = \varepsilon_x - \varepsilon_z$ | 0.505 | 0.470 | 0.370 |
| $t_z^{[1,0]}$ | −0.106 | −0.110 | −0.116 |
| $t_x^{[1,0]}$ | −0.472 | −0.466 | −0.464 |
| $\lvert t_{xz}^{[1,0]} \rvert$ | 0.215 | 0.224 | 0.240 |

| Parameter | BL | TL outer | TL inner |
| --- | --- | --- | --- |
| $t_z^{[1,1]}$ | −0.015 | −0.016 | −0.017 |
| $t_x^{[1,1]}$ | 0.073 | 0.068 | 0.055 |
| **Interplane bond** | | | **$dz^2$ hopping (eV)** |
| BL ($Ni^1$-$Ni^2$) | | | −0.560 |
| TL outer-inner ($Ni^3$-$Ni^4$) | | | −0.605 |
| TL inner-outer ($Ni^4$-$Ni^5$) | | | −0.563 |
| BL-TL ($Ni^2$-$Ni^3$) | | | −0.024 |

## 3.2 Layer- and orbital-selective correlations

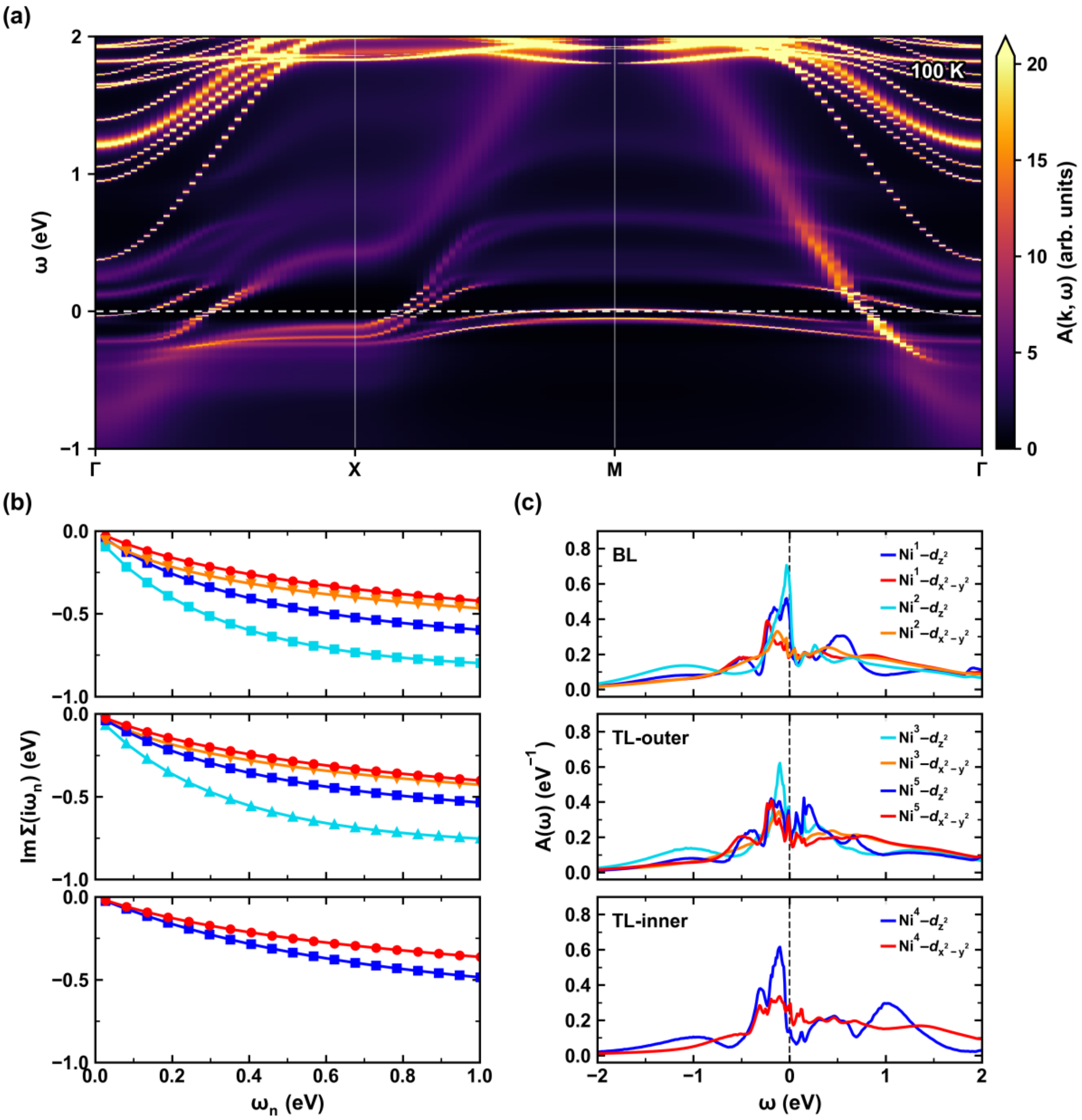

**Figure 2.** Layer- and orbital-selective 100-K charge-self-consistent DMFT results. (a) Momentum-resolved spectral function $A(\mathbf{k}, \omega)$ along Γ–X–M–Γ. (b) Matsubara self-energies for the five inequivalent Ni sites, grouped by BL, TL-outer, and TL-inner environments, with colors distinguishing the $d_{z^2}$ and $d_{x^2-y^2}$ orbitals following the site-resolved color palette labeled in panel (c). (c) The corresponding layer- and orbital-resolved local real-frequency spectral functions.

Starting from the ten-orbital Ni-$e_g$ Wannier subspace, cRPA yields five-site-averaged intraorbital, interorbital direct, and Hund-exchange interactions of 4.783, 3.571, and 0.549 eV, respectively (Table S1), setting the effective Slater parameters $U = F^0 = 4.00$ eV and $J = 0.684$ eV used in WIEN2k-EDMFTF. In the 100 K charge-self-consistent DMFT calculation, all five crystallographically inequivalent Ni sites are treated as separate two-orbital impurities sharing these interaction parameters while developing site- and orbital-resolved self-energies.

The 100 K charge-self-consistent DMFT spectral function $A(\mathbf{k}, \omega)$ along Γ–X–M–Γ in Fig. 2(a) preserves the overall band topology of DFT [Fig. 1(b)] while substantially renormalizing the low-energy bandwidths and compressing the splitting between the two shallow $d_{z^2}$ branches at M to roughly one-third of its DFT value (65 versus 195 meV). Coherent quasiparticle dispersions cross $E_F$ sharply along Γ–X, X–M, and M–Γ, whereas excitations deeper than $|\omega| \gtrsim 0.3$ eV broaden markedly into incoherent spectral weight. Around M, the renormalized $d_{z^2}$ doublet resolves into a shallow upper branch crossing $E_F$ and a flatter occupied branch just below $E_F$. Consistently, the local spectra in Fig. 2(c) retain finite quasiparticle weight at $E_F$ in every layer group, characteristic of a correlated multiorbital metal akin to pressurized $La_3Ni_2O_7$ and $La_4Ni_3O_{10}$ [25,26].

Figures 2(b) and 2(c) resolve this correlated response by Ni site and orbital. At 100 K, the lowest Matsubara frequency is $\omega_0 = 0.0271$ eV, where the BL-averaged imaginary self-energy magnitude, $-\mathrm{Im}\,\Sigma(i\omega_0)$, reaches 0.072 eV for $d_{z^2}$ and 0.043 eV for $d_{x^2-y^2}$. The Matsubara self-energy curves separate clearly across sites, showing stronger electronic scattering on $Ni^2$ than on $Ni^1$ in both orbitals: at $\omega_0$, $-\mathrm{Im}\,\Sigma(i\omega_0)$ equals 0.095 versus 0.049 eV for $d_{z^2}$ and 0.055 versus 0.030 eV for $d_{x^2-y^2}$. This site contrast correlates with differences in axial Ni-O bond geometry, as the TL-facing $Ni^2$ site has longer apical Ni-O distances (2.004 and 2.309 Å) than the surface-facing $Ni^1$ site (1.971 and 2.155 Å). In the local spectra, both BL sites display prominent low-energy $d_{z^2}$ quasiparticle peaks atop a broad incoherent background, whereas their $d_{x^2-y^2}$ features are broader near $E_F$. The coexistence of finite low-energy spectral weight and appreciable quasiparticle incoherence matches the correlated metallic behavior reported for bilayer $La_3Ni_2O_7$ [25].

Within the TL block, the outer planes likewise exhibit larger $-\mathrm{Im}\,\Sigma(i\omega_0)$ than the inner plane $Ni^4$, with outer-plane averages of 0.053 eV for $d_{z^2}$ and 0.032 eV for $d_{x^2-y^2}$ compared with 0.025 and 0.021 eV at $Ni^4$. Between the two outer planes, $-\mathrm{Im}\,\Sigma_{d_{z^2}}(i\omega_0)$ reaches 0.068 eV at the BL-facing $Ni^3$ site versus 0.039 eV at the surface-facing $Ni^5$ site, while their shorter apical Ni-O bonds are nearly identical (1.954 and 1.949 Å), whereas the longer apical bond is stretched at $Ni^3$ (2.302 versus 2.101 Å), consistent with weaker axial hybridization expected from apical bond elongation and stronger electronic incoherence at $Ni^3$. Both outer sites show pronounced low-energy $d_{z^2}$ peaks, while $Ni^4$ retains a sharp occupied-side $d_{z^2}$ feature and exhibits the smallest $-\mathrm{Im}\,\Sigma(i\omega_0)$ in both orbitals, consistent with the outer-inner coherence hierarchy of pressurized $La_4Ni_3O_{10}$ [26]. Across all three layer environments, $-\mathrm{Im}\,\Sigma(i\omega_0)$ is systematically larger for $d_{z^2}$ than for $d_{x^2-y^2}$ at every Ni site, and its enhancement at $Ni^2$ and $Ni^3$ establishes an interface-surface asymmetry in both blocks.

**Table 2.** Local DMFT diagnostics for the 2323 film at 100 K. Entries report layer-group averages of the lowest-Matsubara self-energy magnitude $-\mathrm{Im}\,\Sigma(i\omega_0)$ at $\omega_0 = 0.0271$ eV, the instantaneous longitudinal spin fluctuation $\langle S_z^2 \rangle$, and the charge variance $\langle (\Delta N)^2 \rangle$ in the two-orbital Ni-$e_g$ subspace.

| Observable | BL | TL outer | TL inner |
| --- | --- | --- | --- |
| $-\mathrm{Im}\,\Sigma d_{z^2}(i\omega 0)$ (eV) | 0.072 | 0.053 | 0.025 |
| $-\mathrm{Im}\,\Sigma d_{x^2-y^2}(i\omega 0)$ (eV) | 0.043 | 0.032 | 0.021 |
| $\langle S_z^2 \rangle$ | 0.409 | 0.399 | 0.373 |
| $\langle (\Delta N)^2 \rangle$ | 0.491 | 0.505 | 0.530 |

The local impurity observables summarized in Table 2 reinforce this hierarchy at the group level. The instantaneous longitudinal spin fluctuation $\langle S_z^2 \rangle$ decreases from 0.409 in the BL to 0.399 in TL outer and 0.373 in TL inner. The charge variance $\langle(\Delta N)^2\rangle$ increases over the same sequence, from 0.491 to 0.505 and 0.530, respectively. Here N is the total occupation of the two correlated $e_g$ orbitals on a Ni site and $S_z$ is their total longitudinal spin component.

The simultaneous increase in instantaneous spin fluctuations and decrease in charge variance from the TL-inner site to the BL group reflects stronger local-moment character in the BL. Because the hierarchy in Table 2 represents layer averages, individual interface sites can reach comparable correlation strength, and for instance, the BL-facing TL-outer site $Ni^3$ exhibits the larger $-\mathrm{Im}\ \Sigma_{dz^2}(i\omega_0)$ within the TL and reaches $\langle S_z{}^2\rangle \approx 0.412$, overlapping the BL range. The low-frequency Matsubara self-energy, instantaneous spin fluctuation, and charge variance thus provide mutually consistent measures of site-dependent correlations, whose momentum-resolved magnetic and pairing consequences are examined in the multiorbital FLEX analysis below.

To quantify the low-energy renormalization and its relation to local charge, Table 3 summarizes the orbital-resolved mass enhancements and occupations of the three 2323 environments and the two constituent parent systems. We use the conventional relation

$$(m^*)/(m)=Z^{-1}=1-(\partial \mathrm{Re}\Sigma(\omega))/(\partial\omega)\,|_{\omega=0} \simeq 1-(\partial \mathrm{Im}\Sigma(i\omega_n))/(\partial\omega_n)\,|_{0^+}.$$

For each orbital, we estimate $Z_4$ from a linear fit to $\mathrm{Im}\Sigma(i\omega_n)$ over the first four Matsubara frequencies. The film entries in Table 3 give the mean of the site-resolved mass enhancements $1/Z_4$ and the mean orbital occupations within each layer group (Fig. S3 and Table S2). The comparison values are the published 100 K DFT+DMFT results for $La_3Ni_2O_7$ at 30 GPa and $La_4Ni_3O_{10}$ at 30.5 GPa [51].

**Table 3.** Effective mass enhancements and correlated-subspace occupations at 100 K. The film entries report layer-group averages of site-resolved $m^*/m$ estimates obtained from $1/Z_4$. The last column gives the occupations of $d_{z^2}$ and $d_{x^2-y^2}$ in that order. The parent-compound values are from Ref. [51].

| System and condition | Environment | $m^*/m(d_{z^2})$ | $m^*/m(d_{x^2-y^2})$ | $n_{dz^2}/n_{dx^2-y^2}$ |
| --- | --- | --- | --- | --- |
| 2323 film | BL | 2.527 | 1.866 | 1.128/0.963 |
| 2323 film | TL outer | 2.409 | 1.796 | 1.074/0.945 |
| 2323 film | TL inner | 1.809 | 1.624 | 1.069/0.927 |
| $La_4Ni_3O_{10}$, 30.5 GPa | TL outer | 2.257 | 1.878 | 1.079/1.045 |
| $La_4Ni_3O_{10}$, 30.5 GPa | TL inner | 1.817 | 1.745 | 1.034/0.996 |
| $La_3Ni_2O_7$, 30 GPa | BL | 2.667 | 2.052 | 1.128/1.044 |

Across the three layer groups of the 2323 film, the $d_{z^2}/d_{x^2-y^2}$ mass-enhancement estimates are 2.527/1.866 for BL, 2.409/1.796 for TL outer, and 1.809/1.624 for TL inner. The $d_{z^2}$ channel is therefore more strongly renormalized at every Ni site, matching the orbital hierarchy reported for both parent compounds [51]. Within the trilayer sector, both the film and pressurized $La_4Ni_3O_{10}$ show stronger renormalization on the outer planes than on the inner plane. The two BL sites and the two TL-outer sites span overlapping ranges of $d_{z^2}$ mass enhancements, even though the BL mean is higher. The TL-inner site has the smallest mass enhancement in both orbital channels.

Formal ionic counting provides a global charge reference. The nominal Ni valences are +2.5 and +2.67 for the bilayer and trilayer parent compounds, respectively, giving an average of +2.60 in $La_7Ni_5O_{17}$. The stoichiometric hybrid cell is therefore formally less hole-doped than $La_4Ni_3O_{10}$. Within the film, the projected $e_g$ occupation decreases from 2.092 in the BL to 2.019 in TL outer and 1.996 in TL inner (Table 3), making the inner plane the most hole-rich environment within the projected subspace. At all five film sites, the $d_{z^2}$ occupation exceeds the $d_{x^2-y^2}$ occupation, so $d_{x^2-y^2}$ carries more of the projected hole weight and is also less strongly renormalized. Despite the formal valence trend, both TL layer groups in the film have lower projected $e_g$ occupations than their counterparts in pressurized $La_4Ni_3O_{10}$, with the largest differences in $d_{x^2-y^2}$. This contrast is consistent with a redistribution of charge within the Ni-O hybridized manifold, while also reflecting the different structural conditions of the strained film and pressurized parent compound. Within the film TL, the inner plane is more hole-rich and more coherent, whereas the outer planes retain higher $e_g$ occupation and larger mass enhancements, and the BL exhibits the highest group-averaged mass enhancement in both orbitals.

The atomic-sector probabilities provide a complementary view of local spin physics by resolving the impurity weight into charge and spin sectors. Table 4 compares the six-sector distribution of the film $e_g$ impurities at 100 K with the published parent-compound results [25,26]. Within the film, the parallel-spin $N = 2$ weight rises from 26.66% in TL inner to 29.64% in TL outer and 30.73% in BL. Over the same sequence, the $N = 2$, $S_z = 0$ weight decreases from 28.31% to 26.93% and 26.41%. The $N = 2$ sector accounts for approximately 55-57% of the group-averaged impurity weight, and the $N = 1$ and $N = 3$ sectors retain substantial probabilities. The published $La_4Ni_3O_{10}$ distribution shows the same outer-inner trend [26], and the $La_3Ni_2O_7$ result provides a bilayer reference [25]. In the film, the redistribution between $P_{2,1}$ and $P_{2,0}$ follows the BL > TL outer > TL inner ordering of the group-averaged low-frequency self-energy magnitude and instantaneous longitudinal spin fluctuations. The larger parallel-spin weight in the BL and TL outer is consistent with a Hund-assisted enhancement of local-moment character.

Taken together, the 100 K spectra, self-energies, and local impurity diagnostics show that the orbital hierarchy is shared by all five Ni sites. The TL-inner plane has the weakest low-frequency renormalization and the smallest instantaneous longitudinal spin fluctuation. The BL and TL-outer groups show stronger renormalization on average, with substantial variation between the two inequivalent sites in each group. This site dependence is relevant when relating layer-averaged spectra to the electronic structure of the individual planes.

**Table 4.** Local Ni-$e_g$ atomic-sector probabilities for the 2323 film at 100 K and for the parent compounds. Film entries are layer-group averages. The probabilities are resolved in the density-density $S_z$ basis. $P_{2,1}$ includes both $S_z = \pm 1$ states, and $P_{2,0}$ denotes the $N = 2$, $S_z = 0$ sector. Parent-compound values are from Refs. [25,26].

| System and environment | $P_{0,0}$ | $P_{1,1/2}$ | $P_{2,0}$ | $P_{2,1}$ | $P_{3,1/2}$ | $P_{4,0}$ |
| --- | --- | --- | --- | --- | --- | --- |
| 2323 film, 100 K, BL | 0.64 | 16.75 | 26.41 | 30.73 | 23.76 | 1.71 |
| 2323 film, 100 K, TL outer | 0.95 | 20.05 | 26.93 | 29.64 | 21.03 | 1.41 |
| 2323 film, 100 K, TL inner | 1.21 | 21.62 | 28.31 | 26.66 | 20.76 | 1.44 |
| $La_3Ni_2O_7$, 29.5 GPa, 290 K, BL | 0.40 | 12.40 | 23.60 | 33.30 | 28.10 | 2.30 |
| $La_4Ni_3O_{10}$, 44.3 GPa, 290 K, TL outer | 0.60 | 14.70 | 24.80 | 31.50 | 26.10 | 2.10 |
| $La_4Ni_3O_{10}$, 44.3 GPa, 290 K, TL inner | 1.00 | 18.30 | 27.10 | 27.60 | 24.10 | 1.90 |

## 3.3 Correlated spectra and ARPES-like intensity

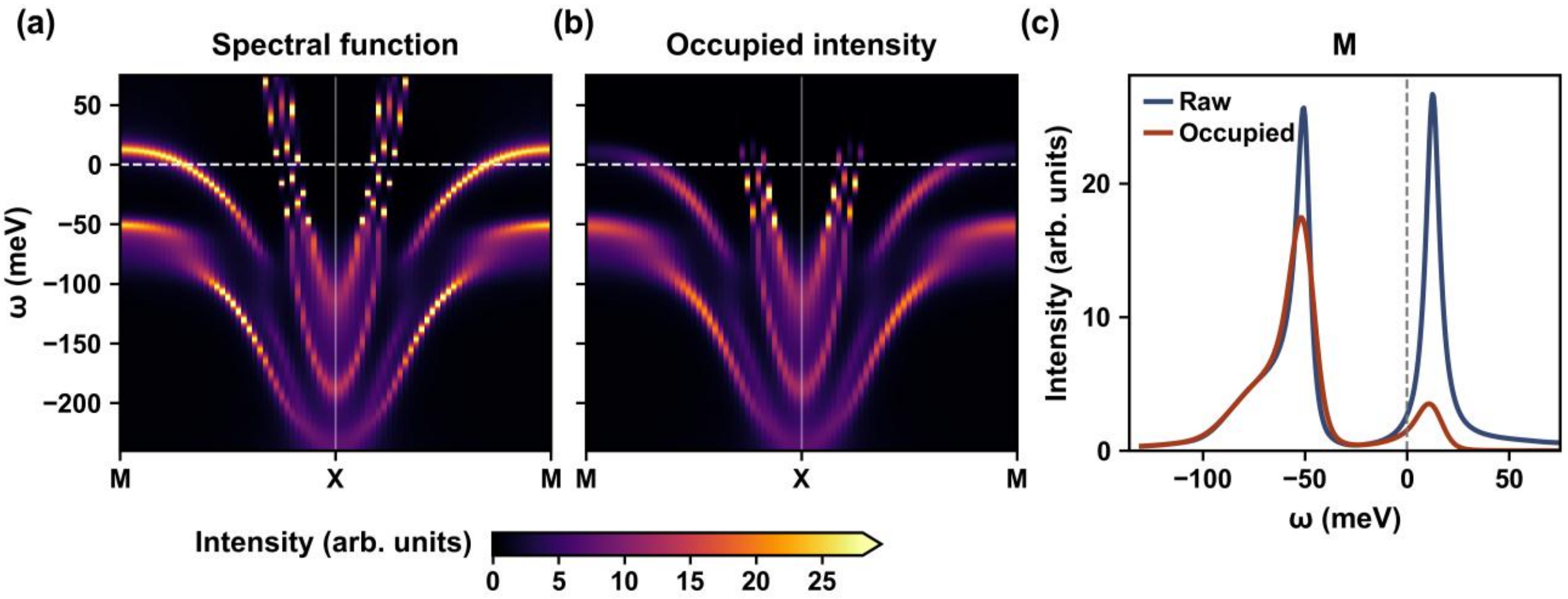

**Figure 3.** Correlated spectral weight and occupied intensity of the 2323 film at 100 K. (a) DMFT spectral function along M–X–M, constructed from the X–M segment and its reflected counterpart. (b) Occupied intensity obtained by multiplying the same spectrum by the 100 K Fermi function and convolving it with a Gaussian of 10 meV FWHM. Panels (a) and (b) share an intensity scale. (c) Total raw and occupied EDCs at M. Dashed lines indicate $E_F$.

To connect the correlated electronic structure with photoemission, Fig. 3 compares the raw 100 K DMFT spectral function $A(\mathbf{k}, \omega)$ along M–X–M [Fig. 3(a)] with the corresponding occupied intensity [Fig. 3(b)], obtained by multiplying $A(\mathbf{k}, \omega)$ by the 100 K Fermi function and convolving along the energy axis with a 10 meV full-width-at-half-maximum (FWHM) Gaussian to model thermal occupation and finite instrumental resolution [55,57,58,60] (the principal occupied dispersions remain robust under 20 meV broadening, Fig. S4). These real-frequency spectra are obtained via maximum-entropy analytic continuation of the self-energy averaged over the final three DMFT iterations, whose reconstructed Matsubara values match the input self-energy within 1.4–8.6 meV across the first six frequencies for all ten site-orbital channels (Fig. S5). Near M, the raw spectrum resolves a shallow doublet whose M-point energy-distribution curve [Fig. 3(c)] exhibits maxima at approximately −51 and +13 meV, whereas multiplying by the Fermi function suppresses the unoccupied +13 meV peak while energy broadening leaves a dominant occupied feature centered near −52 meV.

This renormalized two-branch $d_{z^2}$ manifold offers a natural microscopic assignment consistent with the $\gamma^{\mathrm{II}}$ and $\gamma^{\mathrm{III}}$ features observed by ARPES in strained 2323 films [7]: the upper bilayer-derived $d_{z^2}$ branch disperses across $E_F$ around M in correspondence with the hole-like $\gamma^{\mathrm{II}}$ pocket, whereas local correlations lift the flatter trilayer-derived $d_{z^2}$ branch from −0.17 eV in DFT up to the occupied −52 meV peak, closely echoing the nearly flat $\gamma^{\mathrm{III}}$ branch observed below $E_F$ by ARPES [7]. Consistently, integrating the 100 K occupied intensity within ±25 meV of $E_F$ across the basal plane (Fig. S6) traces the dispersive DFT and Wannier Fermi contours while retaining broadened spectral weight near the zone corners from these shallow $d_{z^2}$ states. Because photon-dependent photoemission matrix elements, which selectively enhance the $\beta$ bands at 103 eV and the $\gamma^{\mathrm{II}}$ and $\gamma^{\mathrm{III}}$ branches at 153 eV in experiment, together with possible film off-stoichiometry, are not included in our calculation, this comparison with experiment remains qualitative.

## 3.4 Dynamical spin fluctuations and superconducting pairing from FLEX

To connect the layer-selective normal-state electronic structure to unconventional superconductivity, we perform self-consistent ten-orbital FLEX calculations on the Wannier Hamiltonian of Table 1. Already in the normal state at $T = 116$ K ($U = 2.0$ eV, $J/U = 0.15$), the dynamical FLEX self-energy independently reproduces both the layer- and orbital-selective coherence hierarchy and the approximate scale of the 100 K DMFT mass enhancements (Table 3 and Figs. S7(b) and S8(b)), yielding $m^*/m$ = 2.62, 2.44, and 2.10 across BL, TL-outer, and TL-inner for $d_{z^2}$ and 1.75, 1.71, and 1.60 for $d_{x^2-y^2}$. Upon cooling to $T = 44$ K, the static spin Stoner factor $\alpha_s(\mathbf{q})$ [Fig. 4(a)] peaks sharply at 0.972 at the incommensurate diagonal wave vector $\mathbf{q}^* = (\pm 0.625\pi, \pm 0.625\pi)$, whereas the charge channel remains weak ($\alpha_c = 0.409$). In momentum space, this nesting vector connects the M-centered bilayer bonding-$d_{z^2}$ hole pocket $\gamma$ to the bilayer hole sheet $\beta'$ via the Brillouin-zone-folded vector $\mathbf{Q}_1 = \mathbf{q}^* + \mathbf{G}$, and also directly spans the Γ-centered electron pocket $\alpha$ and $\beta'$ via $\mathbf{Q}_2 = \mathbf{q}^*$ [arrows in Fig. 4(b)]. Resolving the static spin susceptibility $\chi_s(\mathbf{q}, 0)$ by layer and orbital [Fig. S7(c)] confirms that the $\mathbf{q}^*$ peak is governed by the bilayer $d_{z^2}$ manifold, where the intralayer component reaches $+7.14$ eV$^{-1}$ and the interlayer component plunges to $-5.97$ eV$^{-1}$, signaling strong antiferromagnetic spin fluctuations across the vertical bilayer Ni–O–Ni bond that exceed the trilayer interlayer response ($-0.81$ eV$^{-1}$) by nearly an order of magnitude.

Solving the linearized Eliashberg equation in the normal state at $T = 44$ K establishes a strongly block-selective, bilayer-dominated $A_1$ ($s_{\pm}$) spin-singlet state as the leading pairing instability with eigenvalue $\lambda = 0.95$ (Table S3). Consistent with prior nickelate FLEX studies [12,64], we focus on the pairing-symmetry hierarchy and parameter trends rather than quantitative critical-temperature estimates. Tracking $\lambda(T)$ upon cooling from 116 to 29 K shows that the bilayer $A_1$ eigenvalue grows monotonically from 0.72 through 0.95 at 44 K to exceed unity at low temperature, and raising the Hund ratio to $J/U = 0.25$ further enhances $\lambda$ across the sampled temperature range [Figs. S7(a) and S8(a)]. Decomposing the leading gap function $\Delta(\mathbf{k}, i\omega_0)$ by layer and orbital reveals >99.9% bilayer weight, 98% $d_{z^2}$ orbital character, and 65% bilayer interlayer pairing weight. Projected onto the seven Fermi contours [Fig. 4(b)], decomposing the bilayer $d_{z^2}$ spin-fluctuation pairing kernel across all Fermi-sheet pairs establishes $\gamma \leftrightarrow \beta'$ ($\mathbf{Q}_1$) as the primary pairing channel with 86% of the contour-integrated attractive weight, followed by the secondary $\alpha \leftrightarrow \beta'$ channel ($\mathbf{Q}_2$) at 10%, whereas $\alpha' \leftrightarrow \beta'$ contributes only 4.2%. Together, $\mathbf{Q}_1$ and $\mathbf{Q}_2$ drive a pronounced $s_{\pm}$ sign reversal between the predominantly bilayer $\gamma$ and $\alpha$ pockets (blue) and the bilayer $\beta'$ sheet (red), whereas the trilayer-dominated $\delta$, $\beta$, and $\beta''$ contours carry negligible gap weight.

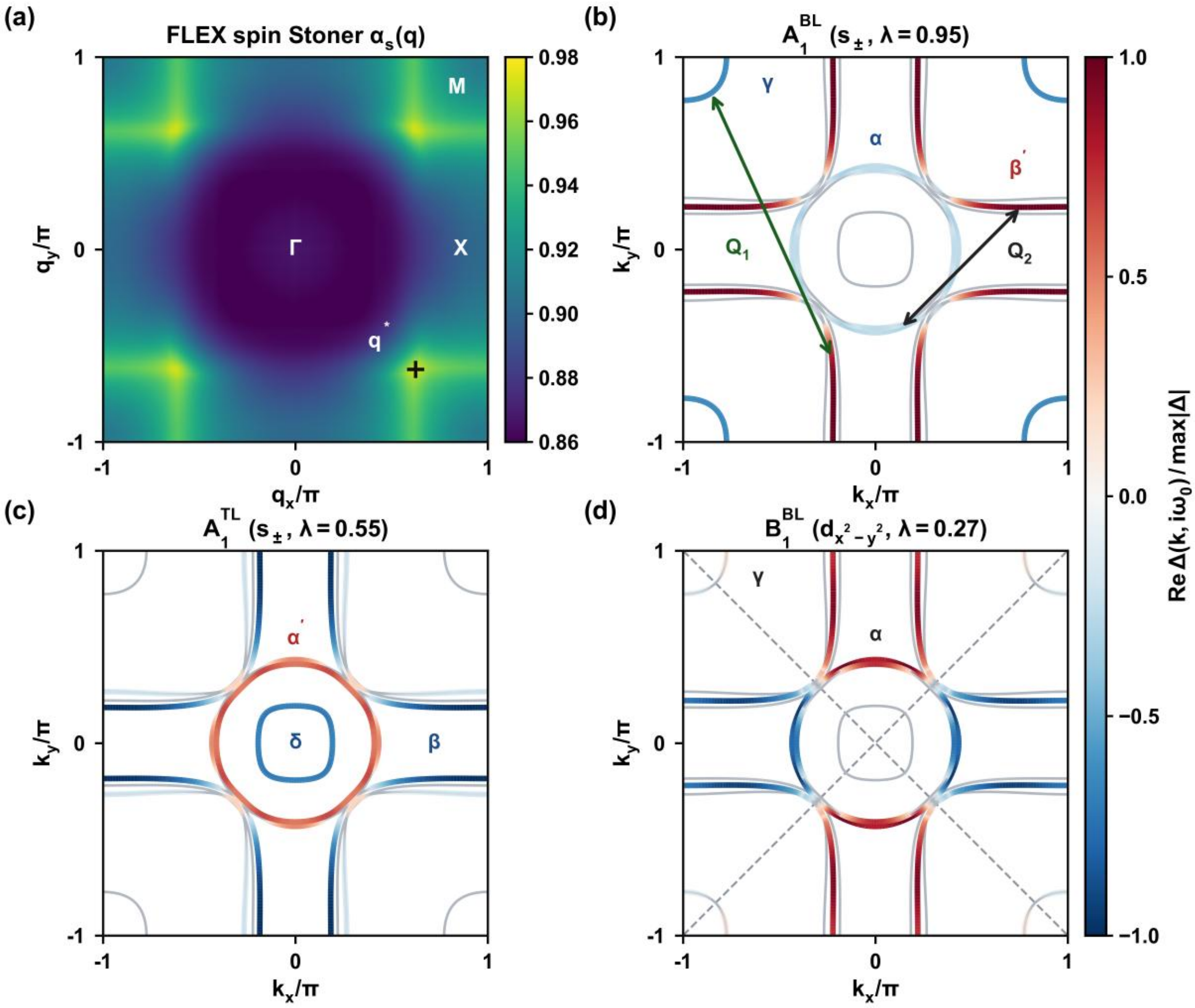

**Figure 4.** Dynamical FLEX spin fluctuations and pairing states at $T$ = 44 K ($U$ = 2.0 eV, $J/U$ = 0.15). (a) Static spin Stoner factor $\alpha_s(\mathbf{q})$, peaking at $\mathbf{q}^* = (\pm 0.625\pi, \pm 0.625\pi)$ (+). (b) Leading bilayer-dominated $A_1$ ($s_\pm$) singlet gap function ($\lambda = 0.95$), with double arrows marking the primary $\mathbf{Q}_1$ ($\gamma \leftrightarrow \beta'$, 86%) and secondary $\mathbf{Q}_2$ ($\alpha \leftrightarrow \beta'$, 10%) sign-reversing pair-scattering channels. (c) Subleading trilayer-dominated $A_1$ ($s_\pm$) singlet gap function ($\lambda = 0.55$). (d) Competing bilayer $B_1$ singlet gap function ($\lambda = 0.27$), with diagonal nodes along $k_x = \pm k_y$. In (b)–(d), gray curves mark the seven Fermi contours and the band-projected gap function Re $\Delta(\mathbf{k}, i\omega_0)$ is normalized to its Fermi-surface maximum.

Because direct bilayer-trilayer hopping is weak, the trilayer block carries the second-leading Eliashberg eigenstate [Fig. 4(c) and Table S3], a trilayer-dominated $A_1$ ($s_\pm$) spin-singlet mode ($\lambda = 0.55$) with 99.8% trilayer weight, 98% $d_{z^2}$ character, and 84% trilayer interlayer pairing. On the trilayer Fermi sheets, it reverses sign between the $\delta$ and $\beta$ contours (blue) and the $\alpha'$ contour (red), closely mirroring the interlayer $s_\pm$ mechanism of pressurized bulk $La_4Ni_3O_{10}$ [64]. All non-$s_\pm$ channels remain well separated, with the leading $d$-wave competitor being a bilayer interorbital $d_{z^2}$–$d_{x^2-y^2}$ $B_1$ singlet at $\lambda = 0.27$ [Fig. 4(d)], while no $B_2$ or $A_2$ state enters the leading singlet spectrum and odd-parity $E$ spin-triplet pairing is strongly suppressed ($\lambda = 0.08$).

The dominance of the bilayer $A_1$ ($s_\pm$) instability persists across our sampled parameter range spanning interaction strength, temperature, Hund coupling, and static self-energy conventions (Figs. S7 and S8). Varying $U$ produces a broad maximum in $\lambda(A_1^{BL})$ peaking near $U$ = 2.0 eV as spin-fluctuation attraction competes against quasiparticle self-energy renormalization, maintaining roughly a twofold or larger lead over $B_1$ across the sampled $J/U$ = 0.15 and 0.25 regimes [Fig. S7(a)] as well as under alternative static self-energy subtractions [Fig. S8(c)]. Furthermore, because the bilayer interlayer gap extends over a several-hundred-meV Matsubara frequency window [Fig. S7(d)], it pairs bonding and antibonding bilayer $d_{z^2}$ states without relying solely on zero-energy Fermi-surface nesting. Lowering the bilayer $d_{z^2}$ onsite level until the bonding $d_{z^2}$ band at M sinks completely below $E_F$ eliminates the $\gamma$ Fermi pocket, yet initially enhances $\lambda(A_1^{\mathrm{BL}})$ while raising its interlayer pairing fraction to 87% before moderating at deeper shifts [Fig. S8(d)]. This incipient-band resilience [12,64] unifies our dynamical FLEX pairing picture with the bilayer-dominated correlation hierarchy found in DMFT. Because the leading pairing instability resides almost entirely within the bilayer block and couples only weakly to the trilayer sector, the pairing onset of the strained 2323 film is governed by its bilayer block without substantial dilution from the weaker trilayer planes, consistent with its bilayer-like onset $T_c$ relative to strained $La_3Ni_2O_7$ films [4,5,7,18]. Moreover, since the leading bilayer and subleading trilayer $s_{\pm}$ modes share $A_1$ symmetry, weak interblock coupling can induce a small proximity gap on the trilayer sheets below $T_c$, suggesting a block-selective two-gap state accessible to low-temperature spectroscopy and superfluid-density probes.

## 4 Conclusion

In summary, by combining DFT, Wannier downfolding, cRPA, charge-self-consistent DMFT, and self-consistent ten-orbital FLEX calculations, we have established a unified microscopic picture of electronic correlations and unconventional pairing in the epitaxially strained 2323 $La_7Ni_5O_{17}$ film. Although seven Ni-$e_g$ bands cross $E_F$ under a shared chemical potential, the weak direct coupling across the bilayer-trilayer interface keeps the energy-offset $d_{z^2}$ manifolds largely block-separated while selectively hybridizing the nearly degenerate $d_{x^2-y^2}$ sheets around $\Gamma$. At 100 K, charge-self-consistent DMFT identifies a correlated multiorbital metallic state with pronounced layer and orbital differentiation, with correlation strength decreasing from the bilayer to the outer trilayer planes and the hole-rich inner trilayer plane, and with $d_{z^2}$ more strongly renormalized than $d_{x^2-y^2}$ at every Ni site. Around M, correlation-driven renormalization compresses the splitting between the shallow bilayer-derived $d_{z^2}$ branch crossing $E_F$ and the flatter occupied trilayer-derived $d_{z^2}$ branch lifted to $-52$ meV, offering a natural microscopic assignment consistent with the $\gamma^{\mathrm{II}}$ and $\gamma^{\mathrm{III}}$ features observed by photoemission.

Self-consistent ten-orbital FLEX calculations independently reproduce this normal-state coherence hierarchy and demonstrate that low-energy magnetic fluctuations are dominated by strong antiferromagnetic interlayer $d_{z^2}$ spin correlations across the vertical bilayer Ni–O–Ni bond, peaking at $\mathbf{q}^* = (\pm 0.625\pi, \pm 0.625\pi)$. In the linearized Eliashberg analysis, these interlayer fluctuations drive a strongly block-selective, bilayer-dominated $A_1$ ($s_{\pm}$) spin-singlet leading pairing instability governed by $\gamma \leftrightarrow \beta'$ ($\mathbf{Q}_1$) and $\alpha \leftrightarrow \beta'$ ($\mathbf{Q}_2$) scattering whose eigenvalue crosses unity at low temperature, decisively outcompeting a subleading trilayer-dominated $A_1$ ($s_{\pm}$) mode as well as competing $B_1$ singlet and spin-triplet channels. Because this interlayer $d_{z^2}$ pairing acts across a broad finite-frequency window, its $s_{\pm}$ dominance remains robust against variations in interaction strength, Hund coupling, static self-energy treatment, and downward bilayer crystal-field shifts into an incipient-$\gamma$ regime. Hybrid 2323 stacking in strained nickelate films thus concentrates both normal-state correlations and interlayer $s_{\pm}$ pairing within the bilayer block while leaving the trilayer block as a weaker, subdominant partner, highlighting stacking-sequence engineering as an effective route to tune correlation and pairing hierarchies in layered nickelates.

## Acknowledgments

We thank Fan Yang (Beijing Institute of Technology) and Cui-Qun Chen (Sun Yat-sen University) for helpful discussions. This work was supported by National Key R&D Program of China (Nos. 2022YFA1402304, and 2023YFA1406200), National Natural Science Foundation of China (Grants Nos. 12274169, 12674006, 12494591, 92565303), the Fundamental Research Funds for the Central Universities, Guangdong Provincial Key Laboratory of Magnetoelectric Physics and Devices (2026B1212170049), Research Center for Magnetoelectric Physics of Guangdong Province (2024B0303390001), and Guangdong Provincial Quantum Science Strategic Initiative (GDZX2601002, GDZX2401010). Some of the calculations were performed at the High Performance Computing Center of Jilin University and using TianHe-1(A) at the National Supercomputer Center in Tianjin.

## Conflict of interest

The authors declare that they have no conflict of interest.

## References

[1] Hualei Sun et al., "Signatures of superconductivity near 80 K in a nickelate under high pressure," *Nature* **621**, 493–498 (2023). doi:10.1038/s41586-023-06408-7

[2] Yanan Zhang et al., "High-temperature superconductivity with zero resistance and strange-metal behaviour in $La_3Ni_2O_{7-\delta}$," *Nature Physics* **20**, 1269–1273 (2024). doi:10.1038/s41567-024-02515-y

[3] Yinghao Zhu et al., "Superconductivity in pressurized trilayer $La_4Ni_3O_{10-\delta}$ single crystals," *Nature* **631**, 531–536 (2024). doi:10.1038/s41586-024-07553-3

[4] Eun Kyo Ko et al., "Signatures of ambient pressure superconductivity in thin film $La_3Ni_2O_7$," *Nature* **638**, 935–940 (2025). doi:10.1038/s41586-024-08525-3

[5] Guangdi Zhou et al., "Ambient-pressure superconductivity onset above 40 K in $(La,Pr)_3Ni_2O_7$ films," *Nature* **640**, 641–646 (2025). doi:10.1038/s41586-025-08755-z

[6] Mengzhu Shi et al., "Pressure induced superconductivity in hybrid Ruddlesden–Popper $La_5Ni_3O_{11}$ single crystals," *Nature Physics* **21**, 1780–1786 (2025). doi:10.1038/s41567-025-03023-3

[7] Zihao Nie et al., "Superconductivity and electronic structures of nickelate thin film superstructures," *Nature* **652**, 628–634 (2026). doi:10.1038/s41586-026-10352-7

[8] Haoliang Shi et al., "The Effect of Carrier Doping and Thickness on the Electronic Structures of $La_3Ni_2O_7$ Thin Films," *Chinese Physics Letters* **42**, 080708 (2025). doi:10.1088/0256-307X/42/8/080708

[9] Guanlin Li, Cui-Qun Chen, Haoliang Shi, Zhengtao Liu, Hao Ma, Fubo Tian, Dao-Xin Yao, and Defang Duan, "Theoretical study on the electronic properties and multiorbital models of $La_3Ni_2O_7$ thin films on $SrLaAlO_4$ (001)," *AAPPS Bulletin* 36, 13 (2026). doi:10.1007/s43673-026-00193-x

[10] Zhihui Luo, Xunwu Hu, Meng Wang, Wei Wu, and Dao-Xin Yao, "Bilayer two-orbital model of $La_3Ni_2O_7$ under pressure," *Physical Review Letters* **131**, 126001 (2023). doi:10.1103/PhysRevLett.131.126001

[11] Yang Zhang, Ling-Fang Lin, Adriana Moreo, Thomas A. Maier, and Elbio Dagotto, "Structural phase transition, $s\pm$-wave pairing, and magnetic stripe order in bilayered superconductor La3Ni2O7 under pressure," *Nature Communications* **15**, 2470 (2024). doi:10.1038/s41467-024-46622-z

[12] Hirofumi Sakakibara, Naoya Kitamine, Masayuki Ochi, and Kazuhiko Kuroki, "Possible high-Tc superconductivity in $La_3Ni_2O_7$ under high pressure through manifestation of a nearly half-filled bilayer Hubbard model," *Physical Review Letters* **132**, 106002 (2024). doi:10.1103/PhysRevLett.132.106002

[13] Yang Zhang, Ling-Fang Lin, Adriana Moreo, Thomas A. Maier, and Elbio Dagotto, "Magnetic correlations and pairing tendencies of the hybrid stacking nickelate superlattice $La_7Ni_5O_{17}$ ($La_3Ni_2O_7/La_4Ni_3O_{10}$) under pressure," *Physical Review B* **112**, 024508 (2025). doi:10.1103/t4zz-zbw1

[14] Zhenfeng Ouyang, Jia-Ming Wang, Rong-Qiang He, and Zhong-Yi Lu, "DFT+DMFT study of correlated electronic structure in the monolayer–trilayer phase of $La_3Ni_2O_7$," *Physical Review B* **111**, 125111 (2025). doi:10.1103/PhysRevB.111.125111

[15] Zhenfeng Ouyang, Rong-Qiang He, and Zhong-Yi Lu, "Phase diagrams and two key factors to superconductivity of Ruddlesden–Popper nickelates," *Physical Review B* **112**, 045127 (2025). doi:10.1103/1412-nfzm

[16] Yi-Feng Zhao and Antia S. Botana, "Electronic structure of Ruddlesden–Popper nickelates: Strain to mimic the effects of pressure," *Physical Review B* **111**, 115154 (2025). doi:10.1103/PhysRevB.111.115154

[17] Zihao Huo, Zhihui Luo, Peng Zhang, Aiqin Yang, Zhengtao Liu, Xiangru Tao, Zihan Zhang, Shumin Guo, Qiwen Jiang, Wenxuan Chen, Dao-Xin Yao, Defang Duan, and Tian Cui, "Modulation of the octahedral structure and potential superconductivity of $La_3Ni_2O_7$ through strain engineering," *Science China Physics, Mechanics & Astronomy* 68, 237411 (2025). doi:10.1007/s11433-024-2583-y

[18] Yu-Han Cao, Kai-Yue Jiang, Hong-Yan Lu, Da Wang, and Qiang-Hua Wang, "Strain-engineered electronic structure and superconductivity in $La_3Ni_2O_7$ thin films," *Science China Physics, Mechanics & Astronomy* 69, 247412 (2026). doi:10.1007/s11433-025-2861-x

[19] Huan Wu, Yi-Feng Zhao, and Antia S. Botana, "Pressure and strain tuning of the alternating bilayer–trilayer Ruddlesden–Popper nickelate $La_7Ni_5O_{17}$: Crystal and electronic structure," *Physical Review B* **114**, 254520 (2026). doi:10.1103/fjzx-qvsw

[20] Yang Zhang, Ling-Fang Lin, Adriana Moreo, Satoshi Okamoto, Thomas A. Maier, and Elbio Dagotto, "Electronic structure, and magnetic and superconducting pairing tendencies of the alternating single layer-bilayer stacking nickelate $La_5Ni_3O_{11}$ under pressure," *Physical Review B* **112**, 094515 (2025). doi:10.1103/1mr2-s6s8

[21] Cui-Qun Chen, Ming Zhang, Fan Yang, and Dao-Xin Yao, "Pairing mechanism and superconductivity in 1313 phase $La_3Ni_2O_7$," *Chinese Physics Letters* **43**, 070711 (2026). doi:10.1088/0256-307X/43/7/070711

[22] Yang Zhang, Ling-Fang Lin, Adriana Moreo, Thomas A. Maier, and Elbio Dagotto, "Tunable Superconductivity in 1313-$La_3Ni_2O_7$: Suppressed under Compression and Possible $s^{\pm}$ Pairing under Tension," arXiv:2606.17273 (2026), preprint.

[23] Frank Lechermann, Jannik Gondolf, Steffen Botzel, and Ilya M. Eremin, "Electronic correlations and superconducting instability in $La_3Ni_2O_7$ under high pressure," *Physical Review B* **108**, L201121 (2023). doi:10.1103/PhysRevB.108.L201121

[24] Jiangang Yang et al., "Orbital-dependent electron correlation in double-layer nickelate $La_3Ni_2O_7$," *Nature Communications* **15**, 4373 (2024). doi:10.1038/s41467-024-48701-7

[25] Zhenfeng Ouyang, Jia-Ming Wang, Jing-Xuan Wang, Rong-Qiang He, Li Huang, and Zhong-Yi Lu, "Hund electronic correlation in $La_3Ni_2O_7$ under high pressure," *Physical Review B* **109**, 115114 (2024). doi:10.1103/PhysRevB.109.115114

[26] Jing-Xuan Wang, Zhenfeng Ouyang, Rong-Qiang He, and Zhong-Yi Lu, "Non-Fermi liquid and Hund correlation in $La_4Ni_3O_{10}$ under high pressure," *Physical Review B* **109**, 165140 (2024). doi:10.1103/PhysRevB.109.165140

[27] Siheon Ryee, Niklas Witt, and Tim O. Wehling, "Quenched pair breaking by interlayer correlations as a key to superconductivity in $La_3Ni_2O_7$," *Physical Review Letters* **133**, 096002 (2024). doi:10.1103/PhysRevLett.133.096002

[28] Viktor Christiansson, Francesco Petocchi, and Philipp Werner, "Correlated electronic structure of $La_3Ni_2O_7$ under pressure," *Physical Review Letters* **131**, 206501 (2023). doi:10.1103/PhysRevLett.131.206501

[29] Yingying Cao and Yi-feng Yang, "Flat bands promoted by Hund's rule coupling in the candidate double-layer high-temperature superconductor $La_3Ni_2O_7$ under high pressure," *Physical Review B* **109**, L081105 (2024). doi:10.1103/PhysRevB.109.L081105

[30] Benjamin Geisler, Laura Fanfarillo, James J. Hamlin, Gregory R. Stewart, Richard G. Hennig, and P. J. Hirschfeld, "Optical properties and electronic correlations in $La_3Ni_2O_7$ bilayer nickelates under high pressure," *npj Quantum Materials* **9**, 89 (2024). doi:10.1038/s41535-024-00690-y

[31] I. V. Leonov, "Electronic structure and magnetic correlations in the trilayer nickelate superconductor $La_4Ni_3O_{10}$ under pressure," *Physical Review B* **109**, 235123 (2024). doi:10.1103/PhysRevB.109.235123

[32] Zhen Fan et al., "Superconductivity in nickelate and cuprate superconductors with strong bilayer coupling," *Physical Review B* **110**, 024514 (2024). doi:10.1103/PhysRevB.110.024514

[33] Yuhao Gu, Congcong Le, Zhesen Yang, Xianxin Wu, and Jiangping Hu, "Effective model and pairing tendency in the bilayer Ni-based superconductor $La_3Ni_2O_7$," *Physical Review B* **111**, 174506 (2025). doi:10.1103/PhysRevB.111.174506

[34] Qing-Geng Yang, Da Wang, and Qiang-Hua Wang, "Possible *s*±-wave superconductivity in La3Ni2O7," *Physical Review B* **108**, L140505 (2023). doi:10.1103/PhysRevB.108.L140505

[35] Hanbit Oh and Ya-Hui Zhang, "Type-II t–J model and shared superexchange coupling from Hund's rule in superconducting $La_3Ni_2O_7$," *Physical Review B* **108**, 174511 (2023). doi:10.1103/PhysRevB.108.174511

[36] Kun Jiang, Ziqiang Wang, and Fu-Chun Zhang, "High-temperature superconductivity in $La_3Ni_2O_7$," *Chinese Physics Letters* **41**, 017402 (2024). doi:10.1088/0256-307X/41/1/017402

[37] Henning Schlömer, Ulrich Schollwöck, Fabian Grusdt, and Annabelle Bohrdt, "Superconductivity in the pressurized nickelate $La_3Ni_2O_7$ in the vicinity of a BEC–BCS crossover," *Communications Physics* **7**, 366 (2024). doi:10.1038/s42005-024-01854-9

[38] Chengliang Xia, Hongquan Liu, Shengjie Zhou, and Hanghui Chen, "Sensitive dependence of pairing symmetry on Ni-*eg* crystal field splitting in the nickelate superconductor La3Ni2O7," *Nature Communications* **16**, 1054 (2025). doi:10.1038/s41467-025-56206-0

[39] Jia-Xin Zhang, Hao-Kai Zhang, Yi-Zhuang You, and Zheng-Yu Weng, "Strong pairing originated from an emergent Z2 Berry phase in $La_3Ni_2O_7$," *Physical Review Letters* **133**, 126501 (2024). doi:10.1103/PhysRevLett.133.126501

[40] Zhiming Pan, Chen Lu, Fan Yang, and Congjun Wu, "Effect of rare-earth element substitution in superconducting $R_3Ni_2O_7$ under pressure," *Chinese Physics Letters* **41**, 087401 (2024). doi:10.1088/0256-307X/41/8/087401

[41] Jie-Ran Xue and Fa Wang, "Magnetism and superconductivity in the t–J model of $La_3Ni_2O_7$ under multiband Gutzwiller approximation," *Chinese Physics Letters* **41**, 057403 (2024). doi:10.1088/0256-307X/41/5/057403

[42] Peng Li et al., "Angle-resolved photoemission spectroscopy of superconducting $(La,Pr)_3Ni_2O_7/SrLaAlO_4$ heterostructures," *National Science Review* **12**, nwaf205 (2025). doi:10.1093/nsr/nwaf205

[43] G. Levy, W. Nettke, B. M. Ludbrook, C. N. Veenstra, and A. Damascelli, "Deconstruction of resolution effects in angle-resolved photoemission," *Physical Review B* **90**, 045150 (2014). doi:10.1103/PhysRevB.90.045150

[44] John P. Perdew, Kieron Burke, and Matthias Ernzerhof, "Generalized Gradient Approximation Made Simple," *Physical Review Letters* **77**, 3865–3868 (1996). doi:10.1103/PhysRevLett.77.3865

[45] G. Kresse and J. Furthmüller, "Efficient iterative schemes for ab initio total-energy calculations using a plane-wave basis set," *Physical Review B* **54**, 11169–11186 (1996). doi:10.1103/PhysRevB.54.11169

[46] G. Kresse and D. Joubert, "From ultrasoft pseudopotentials to the projector augmented-wave method," *Physical Review B* **59**, 1758–1775 (1999). doi:10.1103/PhysRevB.59.1758

[47] Arash A. Mostofi, Jonathan R. Yates, Young-Su Lee, Ivo Souza, David Vanderbilt, and Nicola Marzari, "wannier90: A tool for obtaining maximally-localised Wannier functions," *Computer Physics Communications* **178**, 685–699 (2008). doi:10.1016/j.cpc.2007.11.016

[48] F. Aryasetiawan, M. Imada, A. Georges, G. Kotliar, S. Biermann, and A. I. Lichtenstein, "Frequency-dependent local interactions and low-energy effective models from electronic structure calculations," *Physical Review B* **70**, 195104 (2004). doi:10.1103/PhysRevB.70.195104

[49] Peter Blaha, Karlheinz Schwarz, Fabien Tran, Robert Laskowski, Georg K. H. Madsen, and Laurence D. Marks, "WIEN2k: An APW+lo program for calculating the properties of solids," *The Journal of Chemical Physics* **152**, 074101 (2020). doi:10.1063/1.5143061

[50] Kristjan Haule, Chuck-Hou Yee, and Kyoo Kim, "Dynamical mean-field theory within the full-potential methods: Electronic structure of $CeIrIn_5$, $CeCoIn_5$, and $CeRhIn_5$," *Physical Review B* **81**, 195107 (2010). doi:10.1103/PhysRevB.81.195107

[51] Zihao Huo, Peng Zhang, Zihan Zhang, Defang Duan, and Tian Cui, "Electronic correlations and Hund's rule coupling in trilayer nickelate $La_4Ni_3O_{10}$," *Science China Physics, Mechanics & Astronomy* **68**, 127411 (2025). doi:10.1007/s11433-025-2794-6

[52] Kristjan Haule, "Quantum Monte Carlo impurity solver for cluster dynamical mean-field theory and electronic structure calculations with adjustable cluster base," *Physical Review B* **75**, 155113 (2007). doi:10.1103/PhysRevB.75.155113

[53] Emanuel Gull, Andrew J. Millis, Alexander I. Lichtenstein, Alexey N. Rubtsov, Matthias Troyer, and Philipp Werner, "Continuous-time Monte Carlo methods for quantum impurity models," *Reviews of Modern Physics* **83**, 349–404 (2011). doi:10.1103/RevModPhys.83.349

[54] Mark Jarrell and J. E. Gubernatis, "Bayesian inference and the analytic continuation of imaginary-time quantum Monte Carlo data," *Physics Reports* **269**, 133–195 (1996). doi:10.1016/0370-1573(95)00074-7

[55] Andrea Damascelli, Zahid Hussain, and Zhi-Xun Shen, "Angle-resolved photoemission studies of the cuprate superconductors," *Reviews of Modern Physics* **75**, 473–541 (2003). doi:10.1103/RevModPhys.75.473

[56] Sooyoung Jang et al., "Evolution of the Kondo lattice electronic structure above the transport coherence temperature," *Proceedings of the National Academy of Sciences* **117**, 23467–23476 (2020). doi:10.1073/pnas.2001778117

[57] A. Tamai et al., "High-resolution photoemission on $Sr_2RuO_4$ reveals correlation-enhanced effective spin-orbit coupling and dominantly local self-energies," *Physical Review X* **9**, 021048 (2019). doi:10.1103/PhysRevX.9.021048

[58] A. Hunter et al., "Fate of Quasiparticles at High Temperature in the Correlated Metal $Sr_2RuO_4$," *Physical Review Letters* **131**, 236502 (2023). doi:10.1103/PhysRevLett.131.236502

[59] Xiaoyu Deng, Jernej Mravlje, Rok Žitko, Michel Ferrero, Gabriel Kotliar, and Antoine Georges, "How Bad Metals Turn Good: Spectroscopic Signatures of Resilient Quasiparticles," *Physical Review Letters* **110**, 086401 (2013). doi:10.1103/PhysRevLett.110.086401

[60] Liang Si et al., "Closing in on possible scenarios for infinite-layer nickelates: Comparison of dynamical mean-field theory with angular-resolved photoemission spectroscopy," *Physical Review Research* **6**, 043104 (2024). doi:10.1103/PhysRevResearch.6.043104

[61] N. E. Bickers, D. J. Scalapino, and S. R. White, "Conserving Approximations for Strongly Correlated Electron Systems: Bethe-Salpeter Equation and Dynamics for the Two-Dimensional Hubbard Model," *Physical Review Letters* **62**, 961–964 (1989). doi:10.1103/PhysRevLett.62.961

[62] Hiroaki Ikeda, Ryotaro Arita, and Jan Kuneš, "Phase diagram and gap anisotropy in iron-pnictide superconductors," *Physical Review B* **81**, 054502 (2010). doi:10.1103/PhysRevB.81.054502

[63] Jia Li, Markus Wallerberger, Naoya Chikano, Chia-Nan Yeh, Emanuel Gull, and Hiroshi Shinaoka, "Sparse sampling approach to efficient ab initio calculations at finite temperature," *Physical Review B* **101**, 035144 (2020). doi:10.1103/PhysRevB.101.035144

[64] Hirofumi Sakakibara, Masayuki Ochi, Hibiki Nagata, Yuta Ueki, Hiroya Sakurai, Ryo Matsumoto, Kensei Terashima, Keisuke Hirose, Hiroto Ohta, Masaki Kato, Yoshihiko Takano, and Kazuhiko Kuroki, "Theoretical analysis on the possibility of superconductivity in the trilayer Ruddlesden-Popper nickelate $La_4Ni_3O_{10}$ under pressure and its experimental examination: Comparison with $La_3Ni_2O_7$," *Physical Review B* **109**, 144511 (2024). doi:10.1103/PhysRevB.109.144511

[65] Hiroshi Shinaoka, Junya Otsuki, Masayuki Ohzeki, and Kazuyoshi Yoshimi, "Compressing Green's function using intermediate representation between imaginary-time and real-frequency domains," *Physical Review B* **96**, 035147 (2017). doi:10.1103/PhysRevB.96.035147

[66] Niklas Witt, Erik G. C. P. van Loon, Takuya Nomoto, Ryotaro Arita, and Tim O. Wehling, "Efficient fluctuation-exchange approach to low-temperature spin fluctuations and superconductivity: From the Hubbard model to $Na_xCoO_2 \cdot yH_2O$," *Physical Review B* **103**, 205148 (2021). doi:10.1103/PhysRevB.103.205148

[67] Markus Wallerberger, Samuel Badr, Shintaro Hoshino, Sebastian Huber, Fumiya Kakizawa, Takashi Koretsune, Yuki Nagai, Kosuke Nogaki, Takuya Nomoto, Hitoshi Mori, Junya Otsuki, Soshun Ozaki, Thomas Plaikner, Rihito Sakurai, Constanze Vogel, Niklas Witt, Kazuyoshi Yoshimi, and Hiroshi Shinaoka, "sparse-ir: Optimal compression and sparse sampling of many-body propagators," *SoftwareX* **21**, 101266 (2023). doi:10.1016/j.softx.2022.101266

[68] Ming Zhang, Cui-Qun Chen, Dao-Xin Yao, and Fan Yang, "Pairing mechanism and superconductivity in pressurized $La_5Ni_3O_{11}$," *Science China Physics, Mechanics & Astronomy* **69**, 257411 (2026). doi:10.1007/s11433-025-2907-0